\documentclass[twocolumn]{aastex701}
\shorttitle{Gaia binaries in LHAASO fields}
\shortauthors{Zhang, Hao, and Lin}
\newcommand{\dg}{^{\circ}}
\newcommand{\rs}{r_{95}}
\newcommand{\rext}{r_{39}}
\begin{document}
\title{Do Gaia Black Hole Candidates Cluster around LHAASO Sources?}
\author{Jianli Zhang}
\affiliation{National Astronomical Observatories, Chinese Academy of Sciences, Beijing 100101, China}
\email{}
\author{Linlong Hao}
\affiliation{National Astronomical Observatories, Chinese Academy of Sciences, Beijing 100101, China}
\affiliation{Qingdao University of Technology, Qingdao, China}
\email{}
\author{Guanhong Lin}
\affiliation{National Astronomical Observatories, Chinese Academy of Sciences, Beijing 100101, China}
\email{}
\begin{abstract}
Do Gaia DR4 black hole candidates lie close to TeV sources more often than expected by chance? We compare their positions with the 90 sources in the first LHAASO catalog. Within each six-degree sector we shift all binaries together in Galactic longitude at fixed latitude. Of 88 distinct literature systems, only nine can enter a catalog aperture under the reference shifts. Three overlap, compared with 3.64 expected. Gaia BH17 lies 0.114 degrees from a separate published fit to LHAASO J1902+0640. The chance probability for a separation this small rises from 0.015 for this specific pair to 0.055 for the 26 level-1 systems and 0.242 for all 88. Expanding the stellar sample to 115 and adding 70 published Gaussian widths gives six overlaps versus 5.24 expected. In a separate search, four of 152 spectroscopic binaries passing dynamical cuts overlap three catalog fields, versus 6.14 systems expected. Two binaries in the J1945+2424 emission region have spectroscopic mass functions of 4.01 and 4.57 solar masses. Both lie outside the localization circle. Neither orbit establishes that a single black hole supplies the unseen mass. We find no significant excess. The limited sky coverage of the samples leaves room for individual counterparts.
\end{abstract}

\section{Why search for dormant systems?}
The detection of ultrahigh-energy gamma rays from black hole jet systems \citep{jet} raises a question for binaries discovered through orbital motion. Do these systems preferentially lie in regions of TeV emission? A positional excess could motivate follow-up even when the emitting object in a given field is uncertain.

\citet[Section 6.5]{olivera} checked Gaia BH1--3 individually, found no nearby catalog counterpart and proposed extending the search to DR4. \citet{zhou} compared LHAASO sources with several populations, including microquasars, using randomized Galactic distributions. Here we measure how many Gaia systems can contribute to a positional test once their Galactic latitudes and local longitude ranges are fixed. We also ask whether an excess emerges when a separate spectroscopic sample is restricted to stronger dynamical candidates.

\section{Samples and apertures}
\subsection{Gamma-ray positions}
The first LHAASO catalog \citep[1LHAASO]{cat} contains 90 named sources. Removing 36 upper-limit rows leaves 75 KM2A and 69 WCDA detections. We count a star inside the measured Gaussian radius $\rext$ for 103 extended components or inside the statistical 95\% localization radius $\rs$ for 41 unresolved components. The former encloses about 39\% of a circular Gaussian intensity profile. The latter describes uncertainty in the centroid. We therefore also test the localization circles alone.

We compiled 192 fits at 186 distinct coordinates from 32 further journal articles through 2026 December 31. The closest-pair search uses all catalog and supplementary centroids. A separate aperture test adds 70 tabulated circular Gaussian widths, including the jet fields \citep{jet}, G35 \citep{g35}, G25 \citep{g25} and the J1849$-$0001 region \citep{aquila}. All bands and alternate fits remain fixed together. This compilation samples targeted observations unevenly and may miss positions given only in figures or supplementary material. The ancillary tables identify each fit and publication.

\begin{figure*}[t]
\centering
\includegraphics[width=.91\textwidth]{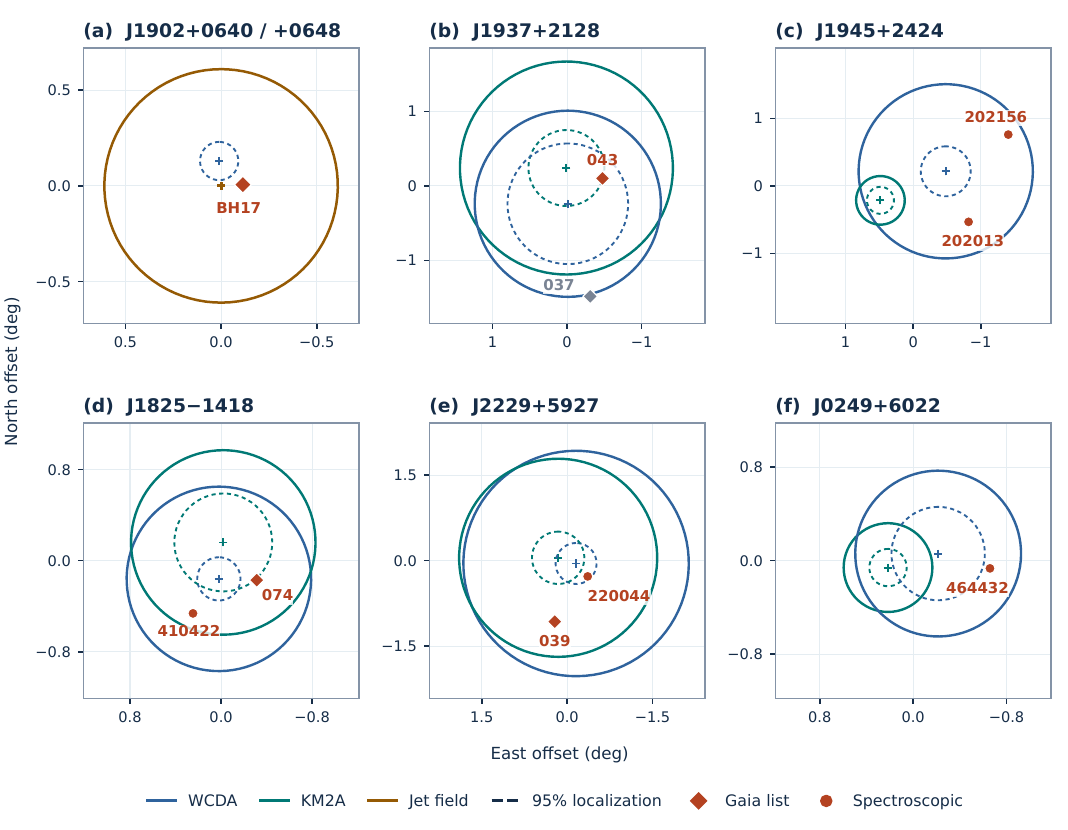}
\caption{Selected Gaia systems in six LHAASO fields. Crosses mark centroids, solid circles show measured Gaussian widths and dashed circles show statistical localizations. In (a) the gold circle is the 25--100 TeV fit J1902+0640 and the dashed circle is 1LHAASO J1902+0648. Diamonds show the Gaia black hole orbit list, with 037 in gray outside the nominal aperture. Circles mark spectroscopic targets, labeled by the first six digits of the DR4 ID. Each panel uses its own angular scale and an orthographic projection centered on the mean catalog coordinates, except (a), centered on J1902+0640.}\label{sky}
\end{figure*}

\subsection{Stellar samples}\label{stellar}
Sample A contains the 26 level-1 entries in the Gaia DR4 black hole orbit table \citep{gaia}. B contains the 29 level-2 entries plus 18, 12 and three additional systems from OpenOrbit, a long-period search and a joint epoch analysis, respectively \citep{open,long,eleven}. We use DR4 identifiers because the same binary can have different names. One entry conflicting with Gaia level 3 is excluded. All six candidates in \citet{mou} are already present. The resulting 88 systems span different selection methods and levels of evidence.

To test sensitivity to the choice of lists we add the 23 vetted OB candidates of \citet[Table C2]{ob} and the six high-priority systems of \citet{liu}. Two IDs repeat, giving 115 distinct systems. Some of these 115 stars also enter sample C below. We analyze the samples separately.

We search the main and supplementary DR4 two-body orbit tables for single-lined spectroscopic and combined astrometric--spectroscopic solutions \citep{sb}. We require at least 12 good velocities, $K/\sigma_K>12$, and $P K^3(1-e^2)^{3/2}\geq9.651\times10^6$ for $P$ in days and $K$ in km s$^{-1}$, corresponding to a mass function near $1\,M_\odot$. The 984 solutions give 976 IDs. Removing 14 in A or B, five other Gaia black hole entries and six variability-selected compact-companion candidates leaves parent C with 951 stars.

For subset H we require at least 18 good velocities, expected spectral signal-to-noise ratio $\geq15$, and no catalog indication of eclipses, double lines or emission. We take the smallest positive primary mass from the orbital mass table, GSP-Phot and photometric or spectroscopic FLAME, requiring at least two estimates with maximum-to-minimum ratio $\leq1.35$. Explicit reuse of a FLAME value counts once. We solve
\begin{equation}
 f=\frac{PK^3(1-e^2)^{3/2}}{2\pi G}
 =\frac{M_2^3\sin^3 i}{(M_1+M_2)^2}
\end{equation}
after shifting $P$ and $K$ down, $e$ up and $i$ toward $90\dg$ by twice their reported errors. We adopt $90\dg$ for unknown inclination. We require $M_2>3\,M_\odot$ and, for joint solutions, agreement within 20\% between the projected photocenter scale and that predicted for the primary. Correlated mass estimates, neglected covariances and possible companion light make this a stress test of total companion mass. It cannot establish the presence of a single dark object. Subset Q also requires zero orbit flags and $\sigma_P/P<0.15$.

\section{Chance coincidences}
We count a star once if it intersects any aperture. Within each $6\dg$ sector starting at Galactic longitude zero we apply one uniform circular longitude shift to all stars, independently between sectors. This preserves signed latitude and circular spacings within a sector, but boundaries can split groups. For a star at latitude $b$ and a circular aperture $(l_j,b_j,r)$, the accessible longitudes satisfy
\begin{equation}
 \sin^2\frac{l-l_j}{2}\leq
 \frac{\sin^2(r/2)-\sin^2[(b-b_j)/2]}{\cos b\cos b_j}.
\end{equation}
We merge intervals per star, sweep the allowed shifts and convolve the sector count distributions. A star is reachable if its allowed phase interval has positive length. Reachability depends on the null model and differs from instrumental exposure.

\begin{deluxetable}{lrrrrr}
\tablecaption{Observed and expected overlaps\label{counts}}
\tablehead{\colhead{Sample}&\colhead{$N$}&\colhead{$R$}&\colhead{$n$}&\colhead{$E_0$}&\colhead{$p$}}
\startdata
A &26&1&0&0.03&1.000\\
B &62&8&3&3.61&0.816\\
A and B &88&9&3&3.64&0.820\\
Expanded &115&12&4&4.99&0.846\\
C &951&73&28&25.19&0.277\\
H &152&21&4&6.14&0.933\\
Q &46&9&1&2.39&0.971\\
\hline
A+B plus fits &88&9&4&3.83&0.593\\
Expanded plus fits &115&12&6&5.24&0.424\\
H plus fits &152&22&5&6.54&0.865
\enddata
\tablecomments{$N$ is the parent size, $R$ the reachable count, $n$ the observed count and $E_0$ the null mean. The unadjusted upper tail is $p=\Pr_0(X\geq n)$. Only the last three rows include supplementary apertures. Rows overlap.}
\end{deluxetable}

Table~\ref{counts} shows that the 33 literature additions to the Gaia level-1 and level-2 lists add no reachable systems in the reference catalog test. Using only the catalog localization circles gives 0, 1 and 3 matches in A, B and C, compared with 0.03, 1.01 and 4.55 expected. The zero count in A is expected in 97.2\% of the shifts. For H the central 95\% range is 3--10. The lower-tail probability of four or fewer is 0.184, so there is little evidence for a deficit either.

We tested sensitivity to stellar selection by permuting H membership within sample C at fixed positions within bins of solution type, longitude and signed latitude. Convolving the stratum-specific hypergeometric distributions gives 5.56 expected overlaps ($p=0.900$). Adding magnitude, period, color and velocity count gives 5.33 ($p=0.963$). Estimating local longitude densities from 7063 separate Gaia binaries gives 5.90 H overlaps expected for the measured emission disks alone ($p=0.912$). These checks cannot fully reproduce extinction, scanning or publication selection.

\begin{table*}[t]
\centering
\caption{Principal positional coincidences and boundary controls\label{pairs}}
\footnotesize\setlength{\tabcolsep}{3pt}
\begin{tabular*}{.99\textwidth}{@{\extracolsep{\fill}}lllrll}
\hline
Gaia DR4 ID & Selection & LHAASO field & $d$ (deg) & Radius (deg) & Interpretation\\
\hline
4306674419080509312 & A, BH17 & J1902+0640 & 0.114 & 0.61 & Supplementary Gaussian\\
4306674419080509312 & A, BH17 & J1902+0648 & 0.175 & 0.10 & Outside WCDA localization\\
2018257256114218752 & B, 043 & J1937+2128 & 0.504 / 0.578 & 0.51 / 0.81 & Both localizations, K / W\\
4104288482014341760 & B, 074 & J1825$-$1418 & 0.333 / 0.443 & 0.81 / 0.81 & Both emission disks, W / K\\
2008025716301531392 & B, 039 & J2229+5927u & 1.088 / 1.123 & 1.98 / 1.74 & Both emission disks, W / K\\
464432307125045888 & Expanded & J0249+6022 & 0.461 & 0.71 & W emission disk\\
4266094571682171136 & Expanded, H & J1851$-$0014 & 0.329 & 0.54 & Supplementary W Gaussian\\
\hline
2020131304964980992 & H, Q & J1945+2424 & 0.821 & 1.29 & W disk, 4/4 astrometric tests\\
2021567855600761088 & H & J1945+2424 & 1.074 & 1.29 & W disk, 3/4 astrometric tests\\
2200440770861816320 & H & J2229+5927u & 0.305 & 0.36 & W localization, no astrometric passes\\
4104227699642812928 & H & J1825$-$1418 & 0.379 & 0.81 & W disk, astrometry insufficient\\
2058298518972673408 & C & J2005+3415 & 0.082 & 0.15 & K localization, fails H\\
4156593143486667904 & C & J1834$-$0831 & 0.248 & 0.28 & K localization, fails H\\
\hline
1825519537883374080 & B, 037 & J1937+2128 & 1.278 & 1.25 & Outside W disk\\
4156694466037589248 & H & J1834$-$0831 & 0.410 & 0.40 & Outside K disk\\
4321282977255958912 & H, Q & J1924+1609 & 1.481 & 1.45 & Outside W disk\\
\hline
\end{tabular*}
\par\smallskip\begin{minipage}{.98\textwidth}\footnotesize W and K denote WCDA and KM2A. In the Selection column, H and Q are subsets of C. The three-digit labels are Gaia-BHOI numbers. The first block covers all six distinct literature systems in the expanded aperture search. The second block includes all four primary H hits and the two other C localization hits. The last three stars are outside the nominal radii. The electronic tables give all component matches, including alternate fits and catalog flags.\end{minipage}
\end{table*}

\begin{table*}[t]
\centering
\caption{Spectroscopic mass functions and conditional companion masses for four systems in sample C\label{orbits}}
\small
\setlength{\tabcolsep}{4pt}
\begin{tabular*}{.98\textwidth}{@{\extracolsep{\fill}}lcccc@{}}
\hline
&\multicolumn{2}{c}{Inside the measured $\rext$}&\multicolumn{2}{c}{Outside the measured $\rext$}\\
\cline{2-3}\cline{4-5}
Gaia DR4 ID prefix & 202013 & 202156 & 432128 & 415669\\
\hline
\textbf{Mass function} $f$ ($M_\odot$) & \textbf{4.010} & \textbf{4.568} & \textbf{1.023} & \textbf{1.040}\\
Period (days) & $2213\pm27$ & $335.7\pm1.0$ & $209.67\pm0.13$ & $90.662\pm0.051$\\
Velocity semiamplitude (km s$^{-1}$) & $28.20\pm0.20$ & $50.9\pm2.3$ & $36.12\pm0.52$ & $48.05\pm0.78$\\
Eccentricity & $0.391\pm0.011$ & $0.048\pm0.041$ & $0.018\pm0.012$ & $0.035\pm0.019$\\
Good radial velocities & 62 & 42 & 40 & 38\\
Astrometric tests passed & 4/4 & 3/4 & 4/4 & 4/4\\
\hline
Gaia model estimates of $M_1$ ($M_\odot$) & 7.27--9.17 & 7.09--7.52 & 4.07--4.69 & 3.02--3.24\\
Implied $M_{2,\min}$ ($M_\odot$) & 11.03--12.25 & 11.75--12.05 & 4.08--4.38 & 3.56--3.68\\
\hline
1LHAASO field & J1945+2424 & J1945+2424 & J1924+1609 & J1834$-$0831\\
Array & WCDA & WCDA & WCDA & KM2A\\
Separation (deg) & 0.821 & 1.074 & 1.481 & 0.410\\
Emission radius $\rext$ (deg) & $1.29\pm0.11$ & $1.29\pm0.11$ & $1.45\pm0.11$ & $0.40\pm0.07$\\
\hline
\end{tabular*}
\par\smallskip
\begin{minipage}{.98\textwidth}\footnotesize
The catalog orbit alone gives $f$. For each Gaia primary mass $M_1$, we set $i=90\dg$ to obtain the minimum total companion mass $M_{2,\min}$. The ranges span the Gaia models at fixed orbital parameters. For 202013, using the SpecCLIP initial mass of $1.66\,M_\odot$ as a trial present mass gives $M_{2,\min}=6.37\,M_\odot$. Table~\ref{pairs} lists full IDs. Only 202013 and 202156 enter the reference overlap count.
\end{minipage}
\end{table*}

\section{Individual fields}
\subsection{The closest literature pair}
Gaia BH17 is $0.11405\dg$ from the 25--100 TeV centroid J1902+0640 in Supplementary Table 1 of \citet{jet}. It falls inside the $0.61\dg$ Gaussian width but outside the localization of 1LHAASO J1902+0648 (Figure~\ref{sky}). The probability of a separation this small is 0.0154 for the specified pair. Using this distance as a common radius about every compiled centroid gives 0.0553 for A. Only BH17 can attain that threshold in A. The probability rises to 0.2425 for all 88 systems and 0.439 for the expanded 115. One of 33 nearby same-type Gaia controls reaches the threshold. Matching latitude, magnitude and color gives a weighted fraction of 0.059 with effective sample size 10.7. None of these probabilities estimates the reliability of an individual identification.

\subsection{Other catalog fields}
Gaia-BHOI-043 is the sole B system inside both array localizations of a single source. At J1937+2128 the KM2A margin is only $0.006\dg$, comparable to the precision of the tabulated coordinates. The search-wide double-localization probability is 0.085, or 0.092 after adding the pointing terms of \citet{cat} in quadrature. The KM2A component is flagged for sensitivity to Galactic diffuse emission. Excluding such components removes the double localization while retaining the WCDA overlap.

Gaia-BHOI-074 and Gaia-BHOI-039 intersect extended emission in both arrays but lie outside both localization circles (Table~\ref{pairs}). \citet{an} report radial-velocity support for the nearly face-on orbit of 043 and weaker constraints for 074 and 039. \citet{guo} discuss a wide tertiary around 074. These assessments concern the binaries. They provide no evidence of a gamma-ray connection.

The expanded search adds two high-priority targets already listed by \citet{liu}. One overlaps J0249+6022. The other intersects three Gaussian fits in the J1851$-$0014, J1851$-$0000 and J1850$-$0004 fields \citep{aquila,g35}. We count these three fits as one match. The 23 OB candidates add no overlap. Considering all 56 systems in the broader list of \citet{liu} separately gives four primary overlaps versus 4.45 expected ($p=0.759$).

\subsection{What do the mass functions imply?}
Table~\ref{orbits} compares two of the four H matches with two binaries just outside the measured emission radii. All four pass the split-band velocity checks (Section~\ref{checkC}). Their spectroscopic mass functions depend only on $P$, $K$, and $e$. A large $f$ sets a lower bound on the total companion mass but cannot distinguish a single black hole from an unresolved stellar pair.

\textit{202013} has $f=4.010\,M_\odot$ and passes all four astrometric tests. The Gaia primary mass estimates of $7.27$--$9.17\,M_\odot$ imply an edge-on companion mass of $11.03$--$12.25\,M_\odot$. SpecCLIP instead gives an initial mass of $1.66\,M_\odot$ \citep{feng}. Even if the primary has that mass today, the companion system must contain at least $6.37\,M_\odot$ for the catalog orbit. A black hole is possible, but a 4.914-day TESS eclipse template fitted to 161 Gaia $G$ measurements gives a depth of 9.7 mmag. An inner eclipsing pair could account for the unseen mass. An unrelated blend could also produce the dips.

\textit{202156} has the largest mass function, $4.568\,M_\odot$. It passes three of four astrometric tests. Omitting the parallax correction raises the orbital scale from 0.86 to 1.42 times the spectroscopic prediction, outside our accepted range. This sensitivity weakens the case for a black hole despite the large $f$.

\textit{432128} and \textit{415669} have $f=1.023$ and $1.040\,M_\odot$, respectively. Whether the companion mass exceeds $3\,M_\odot$ depends on the primary mass and inclination. Both pass all four astrometric tests. We prioritize 432128 for spectroscopy because it has no Gaia orbit flags and its inferred minimum mass is higher. For 415669, the flagged orbit and proximity to the mass threshold warrant more caution. Neither system rules out ordinary stellar companions.

Both J1945+2424 systems lie outside the $0.37\dg$ WCDA localization circle (Figure~\ref{sky}c). In 100,000 randomized skies, 76.0\% had at least one field containing two or more H systems. The catalog flags J1945+2424 as an uncertain merger. Removing uncertain mergers and components sensitive to diffuse emission leaves two H matches against 3.14 expected.

\subsection{Checks on sample C}\label{checkC}
We reviewed the 28 C matches, one additional star within $0.2\dg$ of a centroid, four stars just outside measured radii and two additional matches in supplementary apertures. We compared velocity amplitudes from two spectral bands (848--858 and 858--868 nm) and full-band block fits with $K$, allowing the larger of 3 km s$^{-1}$ and $0.15K$. We held out each of six time blocks of along-scan data in turn. Four fits varied the parallax correction, noise floor or scan-angle terms. Each required a projected scale within 20\% of the prediction and a held-out rms below 90\% of that without an orbit. These tests reuse Gaia measurements. We assign no sky probability to the subset passing them because we targeted the fields first.

Of the other two H matches, 220044 fails all four astrometric checks and 410422 lacks sufficient astrometry. The separations of 432128 and 415669 exceed the measured radii by $0.031\dg$ and $0.010\dg$, respectively. We exclude both from the reference count. Increasing all measured radii by one reported error gives seven H matches versus 7.55 expected. The closest C pair, $0.08188\dg$ from J2005+3415, fails the mass consistency and projected-orbit cuts. The probability of so close a pair anywhere in C is 0.739.

\begin{figure*}[t]
\centering
\includegraphics[width=.94\textwidth]{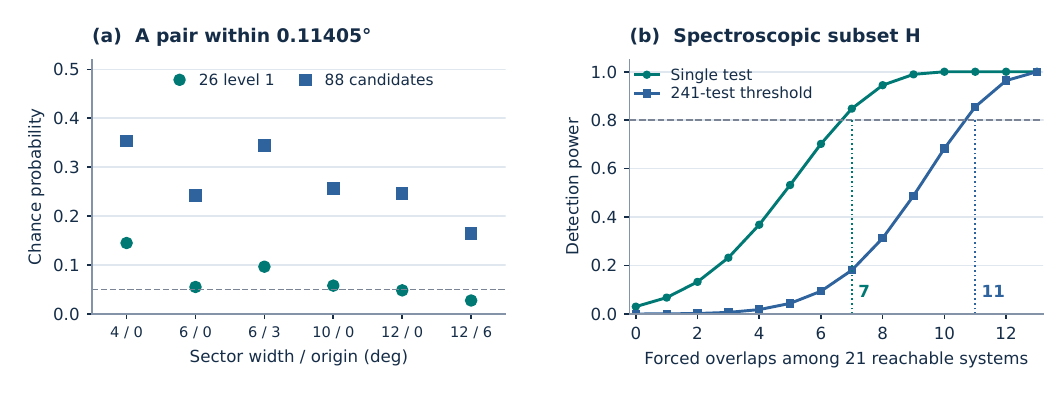}
\caption{Left, the chance of finding a pair at least as close as BH17 varies with sector width and origin. Each point scans all compiled centroids. Right, geometric detection power for H under uniform injection into reachable systems. Vertical guides mark the first counts reaching 80\% power. Horizontal guides indicate 0.05 and 0.8, respectively.}\label{tests}
\end{figure*}

\section{Robustness and implications}
Eight sources have qualifying main and supplementary orbits. Choosing main solutions first gives 152 H systems and preferring the supplementary combined solutions gives 150. The same four matches remain. Raising both velocity count and $K/\sigma_K$ above 20 leaves three matches among 106 systems, with 4.41 expected. Requiring the perturbed mass function itself to exceed $3\,M_\odot$ leaves two among 22, with 2.55 expected.

The analysis is retrospective. Changing sector width and origin gives probabilities of 0.028--0.145 for the A minimum and 0.036--0.128 for the B double localization. We retain the reference geometry and report this sensitivity (Figure~\ref{tests}). No result survives Holm correction \citep{holm} across the 58 reference comparisons. A conservative audit also counts 67 historical trials, 114 additional comparisons, including repeated checks, and two field-count diagnostics. All 241 adjusted values equal unity. Direct simulations reproduce the A minimum and B double-localization probabilities to within 0.001.

Only 21 H systems can reach a catalog aperture. To assess power we force $k$ distinct members of these 21, chosen uniformly, to match. Given $h$ chance matches, the resulting count is $h+k-X$, where $X$ is hypergeometric with population 21, $h$ successes and $k$ draws. The 5\% test requires 10 overlaps and first reaches 80\% power at seven injections. At $0.05/241$ the corresponding counts are 13 and 11.

The main limitation is how few binaries can overlap a gamma-ray source under the reference shifts. Adding systems far from those fields provides little leverage. The present coincidences identify fields for follow-up but establish no physical association. Constraining the TeV-emitting fraction would require an exposure and flux selection model and an independently characterized binary sample.

\section*{Data availability}
The ancillary files contain the input tables, matches, test results and scripts to verify the catalog statistics. The TESS template uses TIC 360664828 in sectors 14, 41 and 54 from \href{https://archive.stsci.edu/}{MAST}. The catalog data come from the \href{https://gea.esac.esa.int/archive/}{ESA Gaia Archive} and \href{https://cdsarc.cds.unistra.fr/viz-bin/cat/J/ApJS/271/25}{CDS J/ApJS/271/25}.

\section*{Acknowledgments}
This work was supported by the National SKA Program of China (Grant Nos.~2025SKA0140100 and 2025SKA0110103) and by the National Natural Science Foundation of China (NSFC) under Grant Nos.~12375108 and U1931111.

We used Gaia data processed by the Gaia Data Processing and Analysis Consortium and TESS data from the NASA mission. OpenAI Codex (GPT-6) assisted with literature searches, analysis code, statistical checks, plotting and drafting.


\begin{thebibliography}{20}
\bibitem[An et al.(2026)]{an} An, Q.-Y., Zhang, Z.-X., Zhou, J., et al. 2026, \href{https://arxiv.org/abs/2612.09953}{arXiv:2612.09953}
\bibitem[Cao et al.(2024)]{cat} Cao, Z., Aharonian, F., An, Q., et al. 2024, ApJS, 271, 25, \doi{10.3847/1538-4365/acfd29}
\bibitem[Cao et al.(2025)]{g35} Cao, Z., Aharonian, F., Axikegu, et al. 2025, ApJ, 979, 70, \doi{10.3847/1538-4357/ad991d}
\bibitem[Cao et al.(2026)]{g25} Cao, Z., Aharonian, F., Bai, Y. X., et al. 2026, A\&A, 715, A464, \doi{10.1051/0004-6361/202661131}
\bibitem[Damerdji et al.(2026)]{sb} Damerdji, Y., Gosset, E., Delchambre, L., et al. 2026, \href{https://arxiv.org/abs/2612.07386}{arXiv:2612.07386}
\bibitem[El-Badry et al.(2026a)]{open} El-Badry, K., Rix, H.-W., Lam, C. Y., et al. 2026a, \href{https://arxiv.org/abs/2612.30798}{arXiv:2612.30798}
\bibitem[El-Badry et al.(2026b)]{long} El-Badry, K., Rix, H.-W., Whitebook, S., et al. 2026b, \href{https://arxiv.org/abs/2612.41239}{arXiv:2612.41239}
\bibitem[Feng et al.(2026)]{feng} Feng, Q., Huang, Y., Wu, H., et al. 2026, \href{https://arxiv.org/abs/2612.41002}{arXiv:2612.41002}
\bibitem[Gaia Collaboration(2026)]{gaia} Gaia Collaboration. 2026, \href{https://arxiv.org/abs/2612.04279}{arXiv:2612.04279}
\bibitem[Guo et al.(2026)]{guo} Guo, Y., Wang, B., Li, J., \& Li, L. 2026, \href{https://arxiv.org/abs/2612.34977}{arXiv:2612.34977}
\bibitem[Holm(1979)]{holm} Holm, S. 1979, Scand. J. Stat., 6, 65
\bibitem[Janssens et al.(2026)]{ob} Janssens, S., Sana, H., Vrancken, J., et al. 2026, \href{https://arxiv.org/abs/2612.10109}{arXiv:2612.10109}
\bibitem[LHAASO Collaboration(2025)]{jet} LHAASO Collaboration. 2025, Natl. Sci. Rev., 12, nwaf496, \doi{10.1093/nsr/nwaf496}
\bibitem[LHAASO Collaboration(2026)]{aquila} LHAASO Collaboration. 2026, Nature Astronomy, 10, 1029, \doi{10.1038/s41550-026-02839-0}
\bibitem[Liu et al.(2026)]{liu} Liu, D., Liu, L., Chang, K., et al. 2026, \href{https://arxiv.org/abs/2612.21534}{arXiv:2612.21534}
\bibitem[Mouzykantskii et al.(2026)]{mou} Mouzykantskii, T., Kaczmarek, Z., \& Belokurov, V. 2026, \href{https://arxiv.org/abs/2612.29369}{arXiv:2612.29369}
\bibitem[Olivera-Nieto et al.(2026)]{olivera} Olivera-Nieto, L., Cowie, F. J., Markoff, S., Fender, R., \& Crook-Mansour, J. 2026, A\&A, 715, A229, \doi{10.1051/0004-6361/202661862}
\bibitem[Tenachi et al.(2026)]{eleven} Tenachi, W., Ibata, R., Ferrone, S., \& Shankar, A. 2026, \href{https://arxiv.org/abs/2612.33435}{arXiv:2612.33435}
\bibitem[Zhou et al.(2026)]{zhou} Zhou, X., Yang, J., Su, Y., et al. 2026, Res. Astron. Astrophys., 26, 095004, \doi{10.1088/1674-4527/ae5f6b}
\end{thebibliography}
\end{document}